\documentclass[twocolumn,trackchanges]{aastex701}

\usepackage{placeins}
\usepackage{amsmath} 

\begin{document}

\shorttitle{Kozai Libration of HD~4113~Ab}

\title{\textit{Gaia} DR4 Reveals the Retrograde Orbit and Kozai Libration of the Eccentric Giant Planet HD~4113~Ab}

\correspondingauthor{Marvin Morgan}
\email{marvinmorgan@ucsb.edu}

\author[0000-0003-4022-6234]{Marvin Morgan}
\email{marvinmorgan@ucsb.edu}
\affiliation{Department of Physics, University of California, Santa Barbara, Santa Barbara, CA 93106, USA}

\author[0000-0002-6618-1137]{Jerry W. Xuan}
\altaffiliation{51 Pegasi b Fellow}
\email{jxuan@ucsb.edu}
\affiliation{Department of Physics, University of California, Santa Barbara, Santa Barbara, CA 93106, USA}

\author[0000-0002-0726-6480]{Darryl Z. Seligman}
\email{dzs@msu.edu} 
\affiliation{Department of Physics and Astronomy, Michigan State University, East Lansing, MI 48824, USA}

\begin{abstract}

High-eccentricity giant planets are natural progenitors of hot Jupiters through migration driven by von Zeipel--Lidov--Kozai (ZLK) cycles. However, testing this formation channel requires measurements of not only eccentricity but also the mutual inclination ($\Delta I$) between the planet and perturber orbits, which cannot be constrained by radial velocities (RVs) alone. HD~4113~A hosts a highly eccentric giant planet discovered via RVs, HD~4113~Ab ($a\simeq1.3$~au, $e\simeq0.90$), and a directly imaged brown dwarf companion, HD~4113~C ($a\simeq32$~au, $e\simeq0.54$). We jointly fit the \textit{Gaia} DR4 epoch astrometry, \textit{Hipparcos} astrometry, and 22~years of RVs for HD 4113 A, along with the relative astrometry of C. This yields a true mass of $2.5^{+0.5}_{-0.6}\,M_{\rm Jup}$ for Ab and the three-dimensional orientations of both orbits. Although the sky-plane inclinations of Ab and C differ by only $\simeq50^\circ$, we find that Ab orbits retrograde relative to the brown dwarf, with a mutual inclination of $\Delta I=113^{+10}_{-7}{}^\circ$. In most posterior draws, the argument of periastron of Ab relative to the invariable plane librates about $90^\circ$. HD~4113~Ab is therefore the first exoplanet known to librate in the Kozai resonance. The eccentricity of Ab oscillates between $\simeq0.76$ and $\simeq0.92$ and is near its maximum today. Even at peak eccentricity, however, the planet typically comes no closer than $\simeq0.11$~au to its host star, too far for efficient tidal migration. These results illustrate that even sustained ZLK cycles driving a giant planet to $e\simeq0.9$ need not lead to the formation of a hot Jupiter.
\end{abstract} 


\section{Introduction}\label{sec:intro}

Doppler surveys have demonstrated that the occurrence rate of giant planets  rises by a factor of $\sim4$ near 1~au and peaks between 1 and 10~au \citep{Cumming2008,Fernandes2019,Wittenmyer2020,Fulton2021}. This is consistent with the core accretion formation scenario, in which the abundance of solids beyond the water ice line facilitates rapid core growth followed by runaway gas accretion prior to disk dispersal \citep{Pollack1996,Ida2004,Kennedy2008}.

Giant planets are generally expected to form on nearly circular orbits due to eccentricity damping by the gas disk \citep{Lin1997,Kley2012}. However, many giant planets have nonzero measured eccentricities---some with $e>0.9$ \citep[e.g.,][]{Naef2001}. Such high eccentricities may arise after disk dispersal through planet--planet scattering \citep{RasioFord1996,Chatterjee2008}, secular chaos \citep{Wu2011}, or von Zeipel--Lidov--Kozai (ZLK) cycles driven by a mutually inclined outer companion (\citealt{vonZeipel1910,Lidov1962,Kozai1962,ItoOhtsuka2019}; see \citealt{Naoz2016} for a review). 

Some of the same processes may also produce hot Jupiters (giant planets with orbital periods $\lesssim$10~d) through high-eccentricity tidal migration. In this scenario, a giant planet is excited onto a highly eccentric orbit that subsequently shrinks and circularizes through tidal dissipation near periastron \citep[see][for a review]{Dawson2018}. Tidal dissipation weakens steeply with increasing distance from the host star \citep{Hut1981}. Therefore, even planets on highly eccentric orbits must pass sufficiently close to their host stars for tides to circularize their orbits within the age of the system  \citep{Eggleton1998,Hansen2010}. Assuming the conservation of orbital angular momentum, a planet with semimajor axis $a_p$ and eccentricity $e_p$ circularizes at
\begin{equation}
a_{\rm final} \simeq a_p\,(1-e_p^2),
\label{eq:afinal}
\end{equation}
which is approximately twice the initial periastron distance for a nearly parabolic orbit \citep{Ford2006}. To become a hot Jupiter with $a_{\rm final}\lesssim0.1$~au, a giant planet would therefore typically have to come within $\simeq0.05$~au of its host star.

High-eccentricity migration predicts a population of hot Jupiter progenitors on wider orbits ($P\gtrsim10$~d) with eccentricities high enough for tides to circularize them \citep{Socrates2012}, although such planets appear to be rarer than expected \citep{Dawson2015,Jackson2023}. Three particularly compelling potential progenitors are HD~80606~b \citep{Naef2001}, TIC~241249530~b \citep{Gupta2024}, and HIP~66074~b \citep{Sozzetti2023,Fitzmaurice2027}, which have eccentricities of $\simeq0.93$--$0.95$, periastron distances of $\simeq0.03$--$0.04$~au, and reside in wide binary systems. Assessing the role of ZLK oscillations in exciting planetary eccentricities requires constraints on both the planet's eccentricity and the mutual inclination between its orbit and that of its perturber. However, these mutual inclinations remain poorly constrained in most systems, making it difficult to evaluate the role of ZLK oscillations in their dynamical evolution.

HD~4113~A, a $\simeq$5~Gyr old G dwarf \citep{Cheetham2018}, hosts HD~4113~Ab, one of the most eccentric giant planets known, with $m_p\sin i\simeq1.6\,M_{\rm Jup}$ and $e\simeq0.9$ \citep{Tamuz2008}. This planet passes within $\simeq$0.13~au of its host star at periastron, which is close to the orbits of typical hot Jupiters. \citet{Tamuz2008} reported curvature in the radial velocity (RV) data indicative of a longer-period companion. This companion, HD~4113~C, was subsequently imaged with VLT/SPHERE at a projected separation of 22~au and identified as a late-T dwarf \citep{Cheetham2018}. Combining the imaging astrometry and RVs, \citet{Cheetham2018} obtained an initial orbit and dynamical mass for HD~4113~C, and showed through dynamical simulations that C could drive strong ZLK cycles in Ab. The system also contains a wide M-dwarf companion, HD~4113~B, at a projected separation of $49\arcsec$ ($\simeq$2000~au; \citealt{Mugrauer2014}). For brevity, we often refer to the individual components of HD 4113 as A, Ab, B, and C.  Whether C drives ZLK cycles in Ab depends on the mutual inclination, $\Delta I$, between their orbits, and measuring it requires the three-dimensional orientations of both orbits. However, RVs alone constrain neither the inclination nor the ascending node of Ab's orbit.

\textit{Gaia} DR4 provides 66~months of epoch astrometry \citep{GaiaDR4_2026, Hernandez2026} that captures the reflex motion of HD~4113~A induced by Ab. In this paper, we combine the DR4 epoch astrometry with the \textit{Hipparcos} position of A, 22~yr of RVs, and VLT/SPHERE and VLTI/GRAVITY astrometry of C \citep{Cheetham2018,Roberts2026} to constrain the three-dimensional orientations of both orbits. We find that HD~4113~Ab orbits retrograde relative to the brown dwarf ($\Delta I\simeq113^\circ$) and is, to our knowledge, the first exoplanet shown to librate in the Kozai resonance. Interestingly, the brown dwarf maintains Ab's extreme eccentricity but is unable to drive it close enough to the star for efficient tidal migration. 

This paper is organized as follows. In Sections~\ref{sec:fit} and \ref{sec:results}, we describe the joint orbit fit and present the results. In Section~\ref{sec:dynamics}, we investigate the dynamical state of the HD~4113 system and assess whether HD~4113~Ab can become a hot Jupiter. In Section~\ref{sec:discussion}, we discuss the origin of the system's orbital architecture and prospects for future observations. We summarize our findings in Section~\ref{sec:conclusion}.

\begin{figure*}
\begin{center}
{\includegraphics[width=\linewidth]{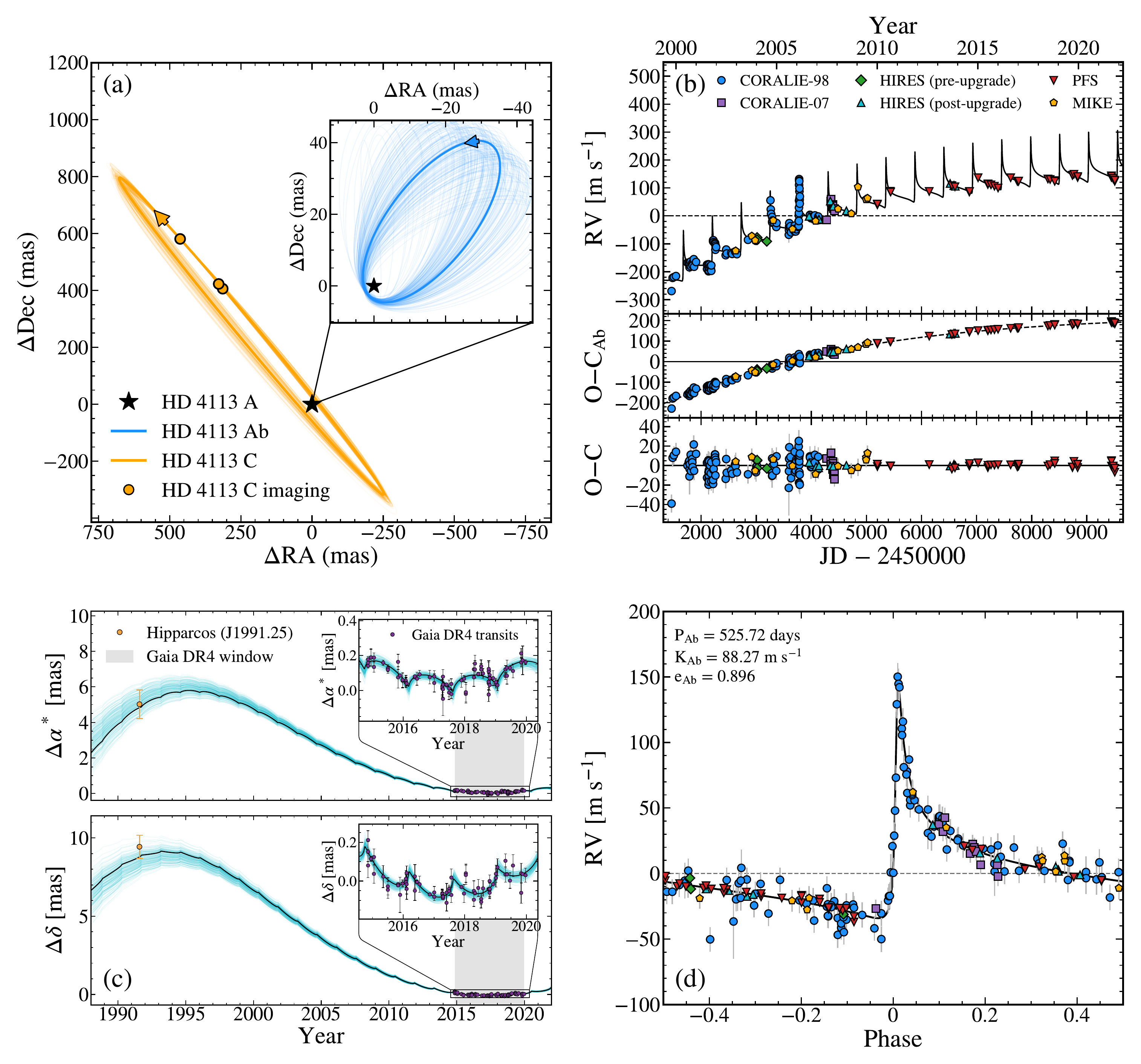}
{\caption{\textbf{Our joint RV and astrometric fit constrains the three-dimensional orbits of HD~4113~Ab and C.} (a): Sky-projected orbit of the brown dwarf HD~4113~C relative to A (orange), with the VLT/SPHERE and VLTI/GRAVITY relative astrometry (points) with the inset showing the orbit of the giant planet HD~4113~Ab (blue). East is left and north is up. (b): CORALIE, HIRES, PFS, and MIKE RVs of the host star with the full model (top), the residuals after removing Ab (middle), and the residuals after removing both Ab and C (bottom). (c): Position of A in right ascension and declination minus uniform motion, with the \textit{Hipparcos} position (orange) and the 77 \textit{Gaia} DR4 transits (purple). (d): RVs with the signal of C removed, phase-folded on the period of Ab. Thick curves show the posterior median orbit (top left) and the highest-posterior draw (other panels); thin curves show 200 random posterior draws.}}  
\label{fig:HD4113_Octofitter_Combined_Plot}}
\end{center}
\end{figure*}

\section{Joint Orbit Fit}\label{sec:fit}

We fit the orbits of HD~4113~Ab and C jointly with Octofitter \citep{Thompson2023}, using \textit{Hipparcos} and \textit{Gaia} DR4 astrometry and RVs of A together with relative astrometry of C (see Figure \ref{fig:HD4113_Octofitter_Combined_Plot}). The orbits are hierarchical: Ab orbits A, and C orbits the A--Ab barycenter. Both companions are too faint to shift the photocenter in the \textit{Hipparcos} or \textit{Gaia} bands, so we treat both as dark (contributing negligible flux); the photocenter therefore traces the reflex motion of A.

\textit{Gaia} DR4 provides 679 along-scan CCD measurements of HD~4113~A in 77 transits from 2014 November to 2019 December \citep{Gaia2016,GaiaDR4_2026,Hernandez2026}. We reduce them to one position per transit, the weighted mean of the CCDs used in the astrometric solution, with an uncertainty set by the scatter among its CCDs and moderated toward the typical scatter of all transits. A jitter term fitted with the orbit absorbs any remaining excess noise. We add the \textit{Hipparcos} position of A at epoch 1991.25 from the 2007 reduction \citep{ESA1997,vanLeeuwen2007}, calibrated against DR4 (HipTyc v0.4; \citealt{ThompsonBlakely2026HipTyc}).

The RVs span 22~yr, from 1999 October to 2021 October, and come from CORALIE on the 1.2~m Euler Telescope \citep{Queloz2000}, HIRES on Keck~I \citep{Vogt1994}, and PFS \citep{Crane2006,Crane2008,Crane2010} and MIKE \citep{Bernstein2003} on the 6.5~m Magellan Clay Telescope. We use the 1999--2007 CORALIE RVs from DACE\footnote{\url{https://dace.unige.ch}}, which include those of \citet{Tamuz2008}, the PFS and MIKE RVs published by \citet{Feng2022}, and the HIRES RVs of \citet{Butler2017}. We exclude eight CORALIE RVs that are inconsistent with the earlier reduction used by \citet{Tamuz2008}. Because the 2007 CORALIE upgrade \citep{Segransan2010} and the 2004 HIRES upgrade shifted the RV zero points, we treat the data before and after each upgrade as separate instruments with their own offsets and jitters. We model the secular acceleration of A for all instruments.

\begin{figure*}
\centering
\includegraphics[width=\linewidth]{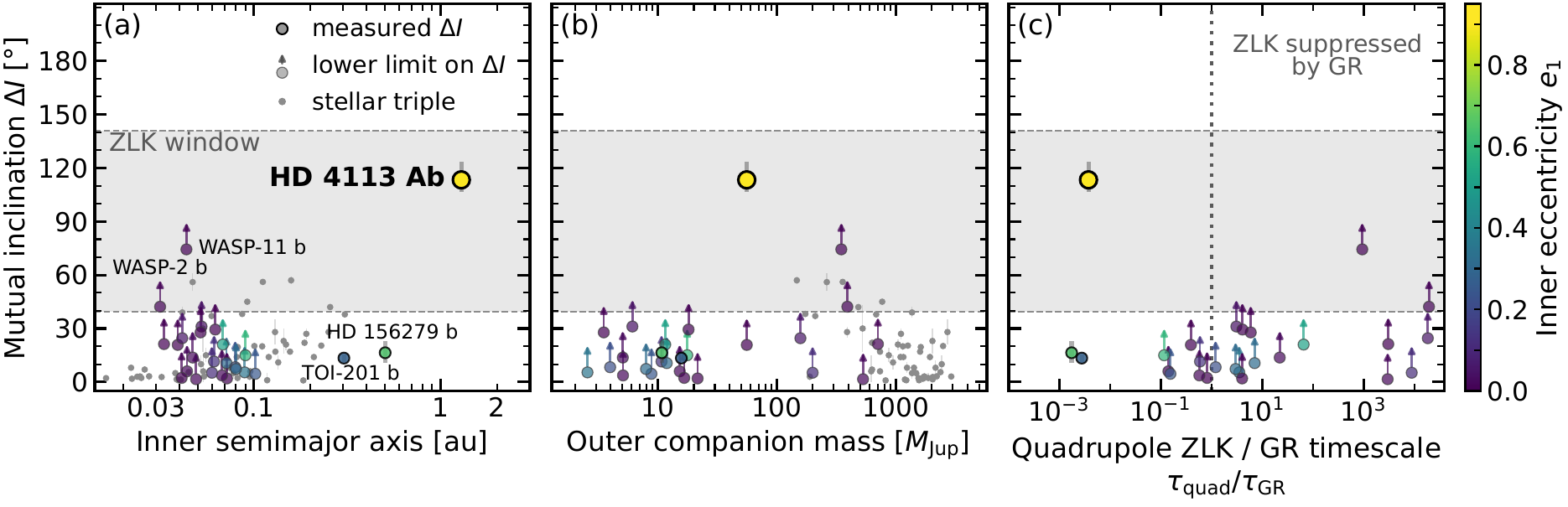}
\caption{\textbf{The retrograde orbit of HD~4113~Ab lies well within the classical ZLK window.} Mutual inclination ($\Delta I$) as a function of (a) inner semimajor axis, (b) outer companion mass, and (c) the ratio of the quadrupole ZLK and GR precession timescales (Equation~\ref{eq:ratio}). Circles show hierarchical systems ($a_2/a_1\geq10$) with inner giant planets, colored by their eccentricity. Error bars indicate true mutual inclinations \citep{Mireles2026,Handley2026} and arrows indicate lower limits \citep{EspinozaRetamal2026,Morgan2026}. Gray dots show compact stellar triples \citep{Borkovits2016,Borkovits2025b,Borkovits2026b,Rappaport2022,Rappaport2023,Rappaport2024}. In panel (c), GR precession is expected to suppress ZLK cycles when $\tau_{\rm quad}/\tau_{\rm GR} >1$ (right side of dotted line). Among the giant planets shown, HD~4113~Ab is the only one with both a measured $\Delta I$ in the classical ZLK window (gray band, $39.2^\circ<\Delta I<140.8^\circ$) and $\tau_{\rm quad}/\tau_{\rm GR}<1$.}
\label{fig:inner_a_mutual_inclination}
\end{figure*}

For HD~4113~C, we use the VLTI/GRAVITY position from UT 2024 November 18 published by \citet{Roberts2026} and two VLT/SPHERE \citep{Beuzit2019} positions that \citet{Cheetham2018} used in their orbit fit: the IFS measurement from UT 2015 October 8 and the IRDIS H2 measurement from UT 2016 July 20.\footnote{We do not use the GRAVITY epoch from UT 2024 November 13, when the fiber was placed $\simeq$11~mas from C.} Compared with a fit that uses GRAVITY as the only relative astrometry of C, the published SPHERE position angles are offset by $\simeq$3.5$^\circ$ at both epochs, while the separations agree. This offset is consistent with twice the SPHERE north angle correction of $-1.75^\circ$ \citep{Maire2016}, which suggests that \citet{Cheetham2018} applied the correction with the opposite sign. We therefore subtract $3.50^\circ$ from the published SPHERE position angles and propagate the uncertainty of the correction.

\begin{deluxetable*}{lccc}[!t]
\setlength{\tabcolsep}{3pt}
\tabletypesize{\footnotesize}
\tablewidth{0pt}
\tablecolumns{4}
\tablecaption{HD 4113: marginal MAP estimates and highest-density intervals for the orbits of C and Ab\label{tab:hd4113_system_orbital_params}}
\tablehead{\colhead{Parameter} & \colhead{MAP\tablenotemark{a}} & \colhead{95.45\% HDI} & \colhead{Prior}}
\startdata
\hline
\multicolumn{4}{c}{Fitted Parameters: Outer Orbit (C)} \\
\hline
$M_{\mathrm{A}}$ ($M_\odot$) & $1.03^{+0.03}_{-0.03}$ & $[0.96,\,1.10]$ & $\mathcal{N}(1.05,\,0.04)$ \\
$M_{\mathrm{C}}$ ($M_{\mathrm{Jup}}$) & $55.5^{+1.4}_{-1.1}$ & $[53.2,\,58.3]$ & log-uniform, $1<M_{\mathrm{C}}<300$ \\
$P_{\mathrm{C}}$ (yr) & $178.7^{+6.4}_{-15.4}$ & $[157.1,\,197.3]$ & log-uniform, $13.7<P_{\mathrm{C}}<2738$ \\
$i_{\mathrm{C}}$ ($^\circ$) & $87.25^{+0.73}_{-0.75}$ & $[85.51,\,85.88]\cup[86.17,\,88.63]$ & $\sin i$, $0<i<180^\circ$ \\
$e_{\mathrm{C}}$ & $0.536^{+0.012}_{-0.012}$ & $[0.511,\,0.561]$ & $\mathcal{U}(0,\,0.99)$ \\
$\omega_{\mathrm{C}}$ ($^\circ$)\tablenotemark{b} & $38.2^{+5.1}_{-4.1}$ & $[31.2,\,49.2]$ & $\mathcal{U}(0,\,360^\circ)$ \\
$\Omega_{\mathrm{C}}$ ($^\circ$)\tablenotemark{b} & $219.42^{+0.31}_{-0.22}$ & $[218.94,\,220.08]$ & $\mathcal{U}(0,\,360^\circ)$ \\
$\theta_{\mathrm{C}}$ ($^\circ$)\tablenotemark{b,c} & $37.75^{+0.22}_{-0.31}$ & $[37.18,\,38.14]$ & $\mathcal{U}(0,\,360^\circ)$ \\
Parallax (mas) & $23.84^{+0.01}_{-0.01}$ & $[23.81,\,23.86]$ & $\mathcal{U}(20,\,28)$ \\
\hline
\multicolumn{4}{c}{Derived Parameters: C} \\
\hline
$a_{\mathrm{C}}$ (au) & $32.42^{+0.84}_{-1.39}$ & $[30.37,\,34.37]$ & \nodata \\
$T_{\mathrm{p,C}}$ (BJD$-2450000$)\tablenotemark{d} & $-220^{+280}_{-190}$ & $[-610,\,300]$ & \nodata \\
$q_{\mathrm{C}}=M_{\mathrm{C}}/M_{\mathrm{A}}$ & $0.051^{+0.002}_{-0.002}$ & $[0.047,\,0.056]$ & \nodata \\
$K_{\mathrm{C}}$ ($\mathrm{m\,s^{-1}}$) & $317.5^{+9.3}_{-12.8}$ &
$[294.5,\,338.8]$ & \nodata \\
\hline
\multicolumn{4}{c}{Fitted Parameters: Inner Orbit (Ab)} \\
\hline
$M_{\mathrm{Ab}}$ ($M_{\mathrm{Jup}}$) & $2.46^{+0.45}_{-0.58}$ & $[1.54,\,3.45]$ & log-uniform, $0.5<M_{\mathrm{Ab}}<100$ \\
$P_{\mathrm{Ab}}$ (day) & $525.72^{+0.58}_{-0.51}$ & $[524.74,\,526.92]$ & log-uniform, $400<P_{\mathrm{Ab}}<700$ \\
$i_{\mathrm{Ab}}$ ($^\circ$) & $37.2^{+12.3}_{-8.3}$ & $[23.2,\,72.1]$ & $\sin i$, $0<i<180^\circ$ \\
$e_{\mathrm{Ab}}$ & $0.896^{+0.004}_{-0.006}$ & $[0.884,\,0.905]$ & $\mathcal{U}(0,\,0.99)$ \\
$\omega_{\mathrm{Ab}}$ ($^\circ$)\tablenotemark{b} & $132.9^{+1.6}_{-1.8}$ & $[129.4,\,136.2]$ & $\mathcal{U}(0,\,360^\circ)$ \\
$\Omega_{\mathrm{Ab}}$ ($^\circ$)\tablenotemark{b} & $358.3^{+13.0}_{-14.0}$ & $[327.5,\,385.8]$ & $\mathcal{U}(0,\,360^\circ)$ \\
$M_{0,\mathrm{Ab}}$ ($^\circ$)\tablenotemark{c} & $328.4^{+2.8}_{-3.2}$ & $[321.9,\,333.7]$ & $\mathcal{U}(0,\,360^\circ)$ \\
\hline
\multicolumn{4}{c}{Derived Parameters: Ab} \\
\hline
$a_{\mathrm{Ab}}$ (au) & $1.29^{+0.02}_{-0.01}$ & $[1.26,\,1.32]$ & \nodata \\
$T_{\mathrm{p,Ab}}$ (BJD$-2450000$)\tablenotemark{d} & $7983.1^{+4.6}_{-4.1}$ & $[7975.2,\,7992.7]$ & \nodata \\
$q_{\mathrm{Ab}}=M_{\mathrm{Ab}}/M_{\mathrm{A}}$ & $0.0023^{+0.0004}_{-0.0005}$ & $[0.0014,\,0.0032]$ & \nodata \\
$M_{\mathrm{Ab}}\sin i_{\mathrm{Ab}}$ ($M_{\mathrm{Jup}}$) & $1.600^{+0.049}_{-0.050}$ & $[1.497,\,1.702]$ & \nodata \\
$K_{\mathrm{Ab}}$ ($\mathrm{m\,s^{-1}}$) & $88.3^{+3.2}_{-3.1}$ & $[82.2,\,94.8]$ & \nodata \\
\hline
\multicolumn{4}{c}{Derived Parameters: Mutual Inclination} \\
\hline
$\Delta I$ ($^\circ$)\tablenotemark{e} & $113.3^{+10.0}_{-6.8}$ & $[99.0,\,138.1]$ & \nodata \\
\enddata
\tablenotetext{a}{Marginal maximum a posteriori (MAP) value with the bounds of the 68.3\% highest-density interval (HDI) that contains it.}
\tablenotetext{b}{Angles follow the \texttt{Octofitter} convention, in which $\omega$ is the argument of periastron of the companion's orbit (the stellar value is $\omega+180^\circ$). Intervals that cross $0^\circ$ are written continuously, with bounds below $0^\circ$ or above $360^\circ$.}
\tablenotetext{c}{At the reference epoch MJD~57936.375 (J2017.5): $\theta_{\mathrm{C}}$ is the position angle of C on the sky (east of north), and $M_{0,\mathrm{Ab}}$ is the mean anomaly of Ab.}
\tablenotetext{d}{Periastron passage nearest the reference epoch.}
\tablenotetext{e}{Mutual inclination of the orbits of Ab and C (Equation~\ref{eq:mutinc}); 0.6\% of the draws have $\Delta I<90^\circ$.}
\tablecomments{$\mathcal{U}(a,b)$ is uniform between $a$ and $b$. $\mathcal{N}(\mu, \sigma)$ is a Gaussian with mean $\mu$ and standard deviation $\sigma$, truncated at $0.1\,M_\odot$. Masses are true masses; Ab orbits A, and C orbits the A--Ab barycenter. The RV offsets and jitters and the \textit{Gaia} DR4 astrometric jitter were also fitted and are not listed. Posterior from the final round of one \texttt{Octofitter} run (65,536 draws).}
\end{deluxetable*}

We adopt log-uniform priors on the masses (0.5--100\,$M_{\rm Jup}$ for Ab and 1--300\,$M_{\rm Jup}$ for C) and periods (400--700~d for Ab and $5\times10^3$--$10^6$~d for C), uniform priors on the eccentricities ($e<0.99$), arguments of periastron, nodes, and orbital phases, and isotropic priors on the inclinations, so that the prior on $\Delta I$ is isotropic as well. For A, we adopt a Gaussian mass prior of $1.05\pm0.04\,M_\odot$ \citep{Cheetham2018} and uniform priors on the parallax (20--28~mas) and proper motion. The RV offsets have uniform priors ($\pm1$~km~s$^{-1}$), and the RV jitters (0.01--100~m~s$^{-1}$) and DR4 jitter ($10^{-4}$--10~mas) have
log-uniform priors.

We sample the posterior with non-reversible parallel tempering in Pigeons \citep{Syed2022,Surjanovic2023}, using 16 chains with a fixed prior reference and 16 with a variational reference \citep{Surjanovic2022}, and a slice sampler as the explorer. We run 16 rounds, doubling the number of scans in each, and keep the 65,536 draws of the final round, during which the sampler completed 436 tempered restarts. Across the key orbital parameters, the rank-normalized split-$\hat{R}$ \citep{Vehtari2021} is at most 1.002 for Ab and 1.12 for C, and the bulk effective sample size is at least 961 for Ab and 439 for C, with the node and inclination of C mixing most slowly. For $\Delta I$, $\hat{R}=1.001$ and the bulk effective sample size is 1733, and its median varies by less than $2^\circ$ among the four quarters of the chain. 

We report marginal maximum a posteriori (MAP) estimates and 68\% highest-density intervals (HDIs) for the orbital parameters of Ab and C (Table~\ref{tab:hd4113_system_orbital_params}). For the orbital parameters of B and quantities derived from our secular analysis (Section~\ref{sec:dynamics}), we quote posterior medians and the 16th and 84th percentiles.

\section{Orbital Architecture of the HD~4113 System}\label{sec:results}
Our joint orbit fit yields an inclination of $i_{\rm Ab}=37^{+12}_{-8}{}^\circ$ for HD~4113~Ab, corresponding to a true mass of $2.5^{+0.5}_{-0.6}\,M_{\rm Jup}$. For the brown dwarf companion HD~4113~C, we measure a nearly edge-on orbit ($i_{\rm C}=87.3\pm0.7^\circ$) with $a_{\rm C}=32.4^{+0.8}_{-1.4}$~au and $e_{\rm C}=0.536\pm0.012$. We summarize the fitted and derived orbital parameters in Table~\ref{tab:hd4113_system_orbital_params}.

While the imaging astrometry and RVs constrain the three-dimensional orbit of C, \textit{Gaia} DR4 epoch astrometry now allows us to measure the inclination ($i$) and longitude of the ascending node ($\Omega$) of Ab's orbit as well. For each posterior draw, we compute the mutual inclination from
\begin{equation}
\cos\Delta I = \cos i_{\rm Ab}\cos i_{\rm C} + \sin i_{\rm Ab}\sin i_{\rm C}\cos(\Omega_{\rm Ab}-\Omega_{\rm C}).
\label{eq:mutinc}
\end{equation}
We find a mutual inclination of $\Delta I=113.3^{+10.0}_{-6.8}{}^\circ$, with only 0.6\% of posterior draws yielding a prograde orbit ($\Delta I<90^\circ$).

Without knowledge of the relative ascending nodes, the difference in sky-plane inclinations places a lower limit on $\Delta I$ \citep[e.g.,][]{Xuan2020, DeRosa2020, Zhang2024, EspinozaRetamal2026}. For HD~4113, the orbital inclinations alone differ by $50^{+9}_{-12}{}^\circ$, and it is the $139^{+13}_{-14}{}^\circ$ difference between the longitudes of ascending nodes that reveals the retrograde configuration.

Figure~\ref{fig:inner_a_mutual_inclination} shows measurements and lower limits on $\Delta I$ for hierarchical systems (defined here as $a_2/a_1\geq10$) hosting an inner giant planet. Most of the available constraints are for transiting hot Jupiters with outer planetary, brown dwarf, or stellar companions \citep[e.g.,][]{EspinozaRetamal2026,Morgan2026}. Among the inner planets shown, HD~4113~Ab has the largest semimajor axis ($a\simeq1.3$~au) and the highest eccentricity ($e\simeq0.90$). It is also the only one with a true $\Delta I$, not merely a lower limit, within the classical ZLK window ($39.2^\circ<\Delta I<140.8^\circ$), although such measurements remain scarce. 

\begin{figure*}
    \centering
    \includegraphics[width=0.95\linewidth]{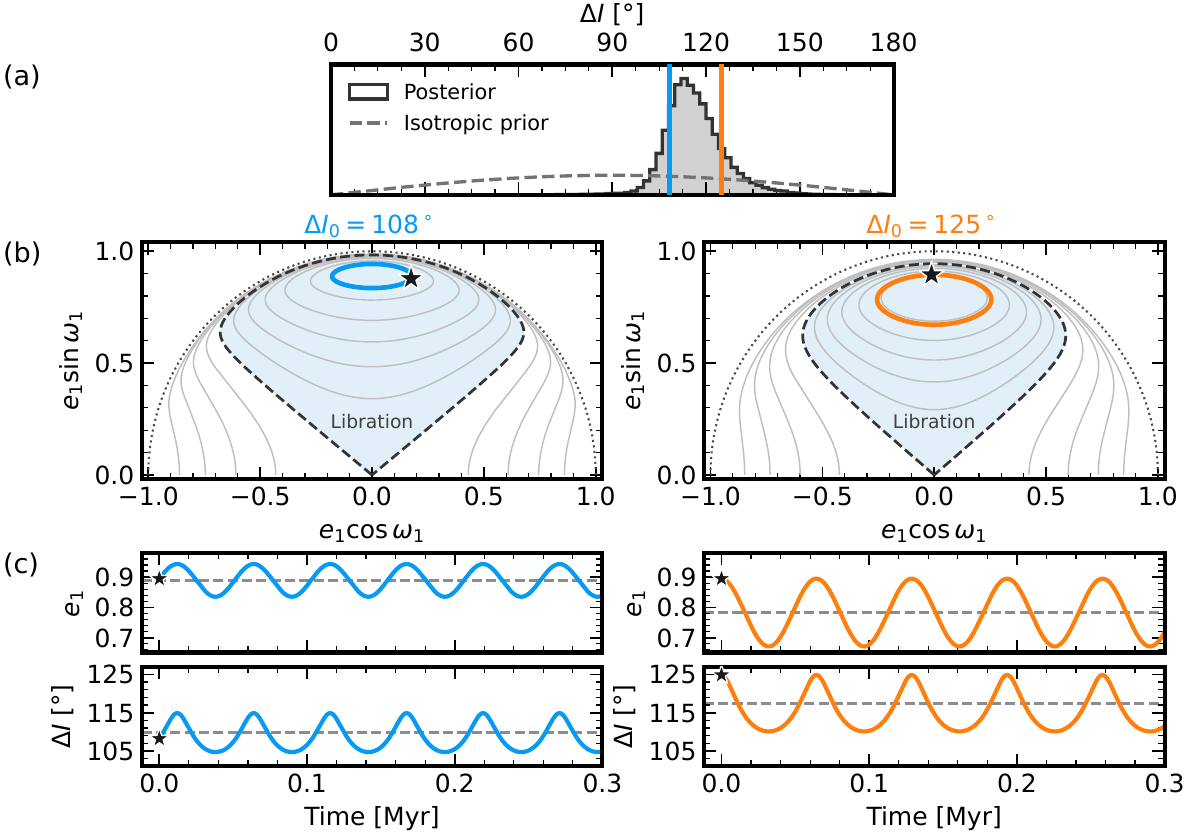}
    \caption{\textbf{HD~4113~Ab librates in the Kozai resonance.} (a) Posterior distribution of the mutual inclination between HD~4113~Ab and C (gray) compared with the isotropic prior (dashed line). The colored lines mark the 16th and 84th percentile values, which are illustrated below. (b) Phase portraits of HD~4113~Ab for these two cases, $\Delta I=108^\circ$ and $125^\circ$. Gray curves mark contours of constant quadrupole-order secular Hamiltonian and the shaded region is the libration island. The separatrix is shown as a dashed curve. The colored curves show each draw's secular evolution over 0.3~Myr, and stars mark the present day. (c) $e_1$ and $\Delta I$ along the same evolution tracks.}
    \label{fig:libration}
\end{figure*}

\section{Dynamics}\label{sec:dynamics}

\subsection{Kozai Libration of HD~4113~Ab}\label{sec:kozai}
The mutual inclination we measure ($\Delta I\simeq113^\circ$) places HD~4113~Ab on a retrograde orbit relative to the brown dwarf HD~4113~C, well within the classical ZLK window. In this section, we show that HD~4113~Ab librates in the Kozai resonance.

We examine the dynamics of HD~4113 in the secular approximation, where the semimajor axes are conserved and the orbits exchange angular momentum on timescales much longer than their orbital periods. Throughout Section~\ref{sec:dynamics}, we denote the orbital elements and masses of Ab and C with subscripts 1 and 2, respectively. For this discussion, we treat the inner system (HD~4113~A, Ab, and C) as an isolated hierarchical triple.\footnote{We neglect the wide stellar companion HD~4113~B ($a_{\rm B}\simeq2400$~au) here since its direct secular perturbations on Ab are much weaker than those from C, and its effect on the orbit of C is negligible over a ZLK cycle of Ab (see Section~\ref{sec:Bdyn}).} Since $a_1/a_2\simeq0.04$, we truncate the secular interaction between Ab and C at quadrupole order in the semimajor axis ratio, $(a_1/a_2)^2$. In addition, Ab carries only $(m_1/m_2)\,[a_1(1-e_1^2)/a_2(1-e_2^2)]^{1/2}\simeq0.5\%$ of the orbital angular momentum of C. We therefore treat Ab as a test particle and the orbit of C as fixed. Following \citet{Naoz2016}, we refer to these two assumptions as the ``test particle quadrupole'' (TPQ) approximation.

In the test-particle limit, the orbital plane of C coincides with the invariable plane, which is perpendicular to the total orbital angular momentum of the inner triple. The inclination of Ab relative to this plane is thus $\Delta I$, and its argument of periastron in this reference frame is $\omega_1$.\footnote{We measure $\omega_1$ from the ascending node of Ab on the invariable plane and $\omega_{\rm Ab}$ (Table~\ref{tab:hd4113_system_orbital_params}) from its ascending node on the sky plane.} We can write the secular Hamiltonian in dimensionless form as \citep[e.g.,][]{Naoz2016,Xuan2020}
\begin{equation}
f_{\rm quad}=(2+3e_1^2)(3\cos^2\Delta I-1)+15e_1^2\sin^2\Delta I\cos2\omega_1.
\label{eq:fquad}
\end{equation}
Since the Hamiltonian does not depend on the longitude of the ascending node of Ab ($\Omega_1$), the component of its orbital angular momentum perpendicular to this plane is conserved. This gives rise to the Kozai constant
\begin{equation}
K=\sqrt{1-e_1^2}\cos\Delta I.
\label{eq:kozaiK}
\end{equation}
For a retrograde orbit such as that of HD~4113~Ab ($K<0$), $\Delta I$ reaches its maximum when $e_1$ is maximum.

Depending on the initial orbital parameters, $\omega_1$ either circulates through $360^\circ$ or librates about $90^\circ$ or $270^\circ$ \citep{Kozai1962,Lidov1962}. In the latter case, the planet is in the Kozai resonance. Since both $K$ and $f_{\rm quad}$ are conserved, we can visualize the secular evolution of Ab by plotting contours of constant $f_{\rm quad}$ at fixed $K$ (Figure~\ref{fig:libration}). Each orbit follows a single contour in the $e_1\cos\omega_1,e_1\sin\omega_1$ plane. Circulating orbits encircle the origin, while librating orbits remain within one of the two libration islands. The separatrix (dashed line) separates librating from circulating orbits and passes through the origin ($e_1=0$). Setting $e_1=0$ in Equations~(\ref{eq:fquad}) and (\ref{eq:kozaiK}) gives $f_{\rm quad}=6K^2-2$ along the separatrix.

We find $K=-0.19^{+0.05}_{-0.06}$ and that 97\% of the posterior draws lie inside the libration island ($f_{\rm quad}<6K^2-2$; \citealt{Antognini2015}). Figure~\ref{fig:libration} illustrates the secular evolution of Ab for two representative posterior draws, where the distance from the origin is $e_1$. The eccentricity typically oscillates between $\simeq0.76$ and $\simeq0.92$. At present, $\omega_1\simeq84^\circ$ and HD~4113~Ab is near the maximum of its eccentricity cycle. Averaged over the posterior, Ab spends $\simeq$25\% of each ZLK cycle at or above its present eccentricity, so it is not unusual to observe it near the maximum of its cycle.

Among the librating posterior draws, we find a 95\% upper limit of $37^\circ$ on the libration amplitude of $\omega_1$. For mean-motion resonances, \citet{Jensen2022} showed that measurement uncertainties can bias the inferred libration amplitudes toward larger values, since larger amplitudes occupy a greater volume of phase space. A similar effect could lead us to overestimate the libration amplitude of HD~4113~Ab. Interestingly, the planet may lie close to the Kozai equilibrium, i.e., the fixed point at the center of the libration island, where both the eccentricity and mutual inclination remain constant. For the measured eccentricity of Ab, this equilibrium occurs at $\omega_1=90^\circ$ and $\Delta I\simeq110^\circ$, both within $1\sigma$ of the values we measure.

In the TPQ approximation, the characteristic timescale for ZLK oscillations is \citep{Antognini2015}
\begin{equation}
\tau_{\rm quad}\simeq\frac{8}{15\pi}\frac{M_\star}{m_2}
\left(\frac{a_2}{a_1}\right)^3
(1-e_2^2)^{3/2}P_1,
\label{eq:tquad}
\end{equation}
which gives $\tau_{\rm quad}\simeq5\times10^4$~yr for HD~4113. General relativistic (GR) precession can suppress ZLK oscillations if it operates on a shorter timescale than $\tau_{\rm quad}$ \citep[e.g.,][]{Fabrycky2007}. The GR precession timescale is given by
\begin{equation}
\tau_{\rm GR}=\frac{2\pi}{\dot{\omega}_{\rm GR}}=\frac{a_1c^2(1-e_1^2)}{3GM_\star}P_1\simeq10^7~{\rm yr}.
\label{eq:tgr}
\end{equation}
Taking $M_\star\simeq1\,M_\odot$, we can express the ratio of the two timescales as
\begin{equation}
\begin{split}
\frac{\tau_{\rm quad}}{\tau_{\rm GR}}\simeq{}&3\times10^{-3}\left(\frac{m_2}{50\,M_{\rm Jup}}\right)^{-1}\left(\frac{a_2}{30\,{\rm au}}\right)^3\\
&\times\left(\frac{a_1}{1\,{\rm au}}\right)^{-4}\frac{(1-e_2^2)^{3/2}}{1-e_1^2}.
\end{split}
\label{eq:ratio}
\end{equation}
Accounting for the uncertainties in the orbital parameters, we find $\tau_{\rm quad}/\tau_{\rm GR}$ is between $3\times10^{-3}$ and $5\times10^{-3}$. Since the GR precession period is more than two orders of magnitude longer than the ZLK timescale, GR precession should have little effect on the eccentricity oscillations of Ab.

Given the eccentric orbit of C ($e_2\simeq0.54$), we estimate the strength of the octupole term relative to the quadrupole term \citep[e.g.,][]{Naoz2016}
\begin{equation}
\epsilon_{\rm oct}=\frac{M_\star-m_1}{M_\star+m_1}\frac{a_1}{a_2}\frac{e_2}{1-e_2^2}\simeq0.03.
\label{eq:eoct}
\end{equation}
For this value of $\epsilon_{\rm oct}$, we expect the quadrupole approximation to capture the main features of the present-day ZLK cycles of Ab. At octupole order, however, $K$ is no longer conserved, and the eccentricity and inclination oscillations can be modulated on timescales much longer than the ZLK period \citep{LithwickNaoz2011}. We leave a detailed investigation of the long-term evolution of Ab to future work.

\begin{figure}
\begin{center}
{\includegraphics[width=\linewidth]{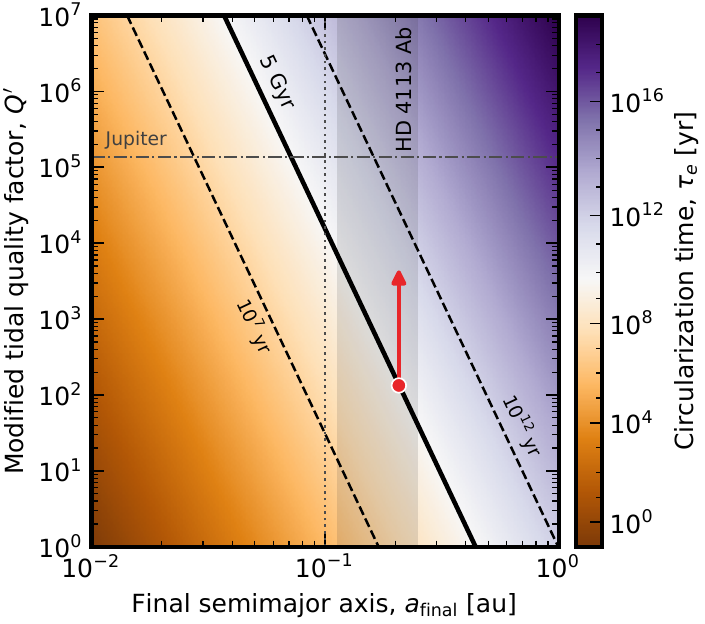}}
\caption{\textbf{HD~4113~Ab is unlikely to become a hot Jupiter through its present ZLK cycles.} Tidal circularization time $\tau_e$ (Equation~\ref{eq:tau_e}) as a function of final semimajor axis $a_{\rm final}$ (Equation~\ref{eq:afinal}) and the planet's tidal quality factor $Q'$. We use $M_\star = 1.03\,M_\odot$, $m_1 = 2.5\,M_{\rm Jup}$, and $R_1 = 1\,R_{\rm Jup}$. Dashed lines mark $\tau_e = 10^7$ and $10^{12}$~yr, and the solid line corresponds to the age of the system, $\simeq$5~Gyr. The gray band marks the $1\sigma$ range of $a_{\rm final}$ of HD~4113~Ab at its peak eccentricity and the dotted line marks the hot Jupiter limit of 0.1~au. The fact that HD~4113~Ab is still eccentric today is unsurprising, as it only requires $Q'\gtrsim10^2$.} 
\label{fig:HD4113_Periastron_Plot}
\end{center}
\end{figure}

\subsection{Prospects for Tidal Migration}\label{sec:tides}
ZLK cycles driven by a distant companion can excite the eccentricity of a giant planet sufficiently for tidal dissipation near periastron to produce a hot Jupiter \citep{Wu2003,Fabrycky2007}. HD~4113~Ab, however, typically comes no closer than $\simeq0.11$~au to its host star over a ZLK cycle. We examine whether tidal dissipation at this distance could circularize and shrink the orbit of Ab within the age of the system.

To do so, we estimate the eccentricity damping timescale due to tides raised on the planet as \citep{GoldreichSoter1966, RasioTout1996},
\begin{equation}
\tau_e=\frac{4Q'}{63}\left(\frac{a_{\rm final}^3}{GM_\star}\right)^{1/2}\frac{m_1}{M_\star}\left(\frac{a_{\rm final}}{R_1}\right)^5,
\label{eq:tau_e}
\end{equation}
where $Q'=3Q/(2k_{2})$ is the modified tidal quality factor of Ab, $k_{2}$ is its tidal Love number, and we assume $R_1=1\,R_{\rm Jup}$. Since this expression applies in the low-eccentricity limit, we evaluate $\tau_e$ at the expected circularization radius, $a_{\rm final}=a_1(1-e_1^2)$ (Equation~\ref{eq:afinal}), following \citet{Wang2026}. This provides an order-of-magnitude estimate of the circularization timescale, since the migration rate also depends on the fraction of each ZLK cycle spent near maximum eccentricity \citep{Anderson2016}.

Even at maximum eccentricity, we find $a_{\rm final}\simeq0.21$~au for HD~4113~Ab, twice the upper limit adopted for hot Jupiters. Using the tidal dissipation measured in Jupiter ($Q'\simeq1.4\times10^5$; \citealt{Lainey2009}), we obtain $\tau_e\simeq5\times10^{12}$~yr (Figure~\ref{fig:HD4113_Periastron_Plot}), three orders of magnitude longer than the age of the system ($\simeq5$~Gyr; \citealt{Cheetham2018}). For $\tau_e$ to be comparable to the system age, Ab would have to come within $\simeq0.04$~au of its host star. This occurs in $<10\%$ of posterior draws, nearly all of which have $\Delta I<110^\circ$. Thus, while the brown dwarf maintains the extreme eccentricity of HD~4113~Ab, it appears unable to drive Ab close enough to the star for efficient tidal migration.

Figure~\ref{fig:HD4113_Periastron_Plot} shows that even at maximum eccentricity, $\tau_e$ exceeds the system age for $Q'\gtrsim10^2$, corresponding to $Q\gtrsim30$ for $k_2=0.5$. This is far below the tidal quality factors inferred for Saturn and Jupiter \citep{Lainey2009,Lainey2012} and the eccentric giant planet HD~80606~b \citep{Laughlin2009,deWit2016}. While the constraint on $Q'$ is weak for HD~4113~Ab, the steep dependence of $\tau_e$ on $a_{\rm final}$ ($\tau_e\propto a_{\rm final}^{13/2}$) makes this method promising for planets with smaller minimum periastron distances. For example, an otherwise similar system with $a_{\rm final}\simeq0.07$~au at maximum eccentricity would have $\tau_e\simeq5$~Gyr given Jupiter's $Q'$. The discovery of such systems with \textit{Gaia} DR4 could provide an independent means of constraining tidal dissipation in giant exoplanets.

\subsection{Limits on Additional Planets}\label{sec:additional_planets}
A sufficiently massive additional planet could suppress the Kozai libration of HD~4113~Ab by inducing rapid apsidal precession of its orbit. To constrain the presence of such planets, we injected synthetic planets with isotropic orientations and eccentricities drawn from a Beta distribution \citep{Kipping2013} into the RV, \textit{Gaia} DR4, and \textit{Hipparcos} residuals after subtracting the best-fit orbits of Ab and C. An injected signal is counted as recovered if the highest peak of a circular-orbit periodogram of the residuals exceeds the 0.1\% false-alarm level and lies within 10\% of the injected period. The combined data reach 50\% completeness at $0.03\,M_{\rm Jup}$ at 10~d, $0.2\,M_{\rm Jup}$ at 1000~d, and $5\,M_{\rm Jup}$ near the orbital period of C, with the RVs providing nearly all of the sensitivity.

The overall dynamical stability of the system also provides a complementary constraint on the possible existence and location of  an additional planet. The orbit of Ab resides between  0.13~au at periastron and 2.4~au at apastron. Therefore,  stable orbits of an additional perturbing planet are confined to $a\lesssim0.03$~au and a narrow region between 4.2 and 5.3~au, with the latter region bounded by the eccentric orbit of Ab \citep{Petrovich2015} and by the stability limit set by C \citep{Holman1999}. These boundaries are approximate given the large mutual inclination between Ab and C. To suppress the libration of Ab, an additional planet would have to induce apsidal precession on a timescale ($1/\dot{\omega}$) shorter than $\tau_{\rm quad}\simeq5\times10^4$~yr (Section~\ref{sec:kozai}). Assuming a circular orbit coplanar with Ab, we estimate that this requires $\gtrsim0.5\,M_{\rm Jup}$ in the inner region and $\gtrsim1\,M_{\rm Jup}$ in the outer region, increasing with orbital separation \citep{LeePeale2003}. We would recover $>99\%$ and $\gtrsim90\%$ of such planets, respectively. In the outer region, C would also drive ZLK cycles in the orbit of such a planet, likely causing it to cross the orbit of Ab. An additional planet is therefore unlikely to suppress the Kozai libration of HD~4113~Ab. 

\subsection{Dynamical Influence of the Wide Stellar Companion}\label{sec:Bdyn}
We constrain the orbit of the wide stellar companion HD~4113~B using \texttt{lofti\_gaia} \citep{Pearce2020}, which adapts the Orbits for the Impatient (OFTI) algorithm \citep{Blunt2017} to wide binaries resolved by \textit{Gaia}. We use the \textit{Gaia} DR4 position, proper motion, and RV of B relative to the barycenter of the inner system (A, Ab, and C) inferred from our joint orbit fit (details in Appendix~\ref{app:C}). We find a semimajor axis of $a_{\rm B}=2400^{+900}_{-600}$~au, an eccentricity of $e_{\rm B}=0.30^{+0.18}_{-0.21}$, and an orbit nearly perpendicular to that of C, with $\Delta I_{\rm BC}=85^{+15}_{-18}{}^\circ$ (Appendix~\ref{app:C}). In $>99.9\%$ of the posterior draws, $\Delta I_{\rm BC}$ also falls within the ZLK window.

Despite the large separation of B, the timescale for B to drive ZLK cycles in C ($\sim2\times10^{7}$~yr) is much shorter than the age of the system. In principle, B could excite the eccentricity of C to the point where its periastron approaches the orbit of Ab, potentially destabilizing the system. Interestingly, however, Ab itself may limit the eccentricity growth of C. The quadrupole moment of the A--Ab pair induces precession of C's orbit on a comparable timescale ($\sim10^{7}$~yr), which could weaken or suppress the ZLK cycles driven by B \citep{Takeda2008}.

\citet{Liu2026} showed that secular chaos induced by B could excite the eccentricity of Ab to $\simeq0.9$. The efficiency of this mechanism depends on the ratio $\mathcal{R}$ of the ZLK timescale of C acting on Ab to that of B acting on C. Applying Equation~\ref{eq:tquad} to both pairs and using Kepler's third law, we obtain
\begin{equation}
\mathcal{R}\simeq\frac{M_{\rm B}}{m_2}
\left(\frac{a_2}{a_1}\right)^{3/2}
\left(\frac{a_2}{a_{\rm B}}\right)^3
\left(\frac{1-e_2^2}{1-e_{\rm B}^2}\right)^{3/2}.
\label{eq:R}
\end{equation}
From the 3-D orbits we measure, $\mathcal{R}\simeq2\times10^{-3}$. In comparison, $\mathcal{R}$ averaged 0.64 prior to tidal circularization in the $N$-body simulation of \citet{Liu2026}, largely because they adopted a tighter, more eccentric orbit for B ($a_{\rm B}=1078$~au, $e_{\rm B}=0.855$). 

Since $\mathcal{R}\ll1$, we expect Ab to follow the slowly changing orbital plane of C adiabatically. While B may have tilted the orbit of C over the lifetime of the system, its direct effect on the mutual inclination between Ab and C is likely small. Whether B could have contributed to the extreme eccentricity of Ab over longer timescales remains an open question, and could be addressed by future analyses of the secular evolution of this four-body system.

\section{Discussion}\label{sec:discussion}

\citet{Cheetham2018} proposed that the extreme eccentricity of HD~4113~Ab is driven by ZLK cycles from the brown dwarf. \textit{Gaia} DR4 supports this picture and reveals that the planet is in fact on a retrograde orbit relative to C and librates in the Kozai resonance. In libration, the eccentricity of Ab stays high but, in most posterior draws, never becomes large enough for tides to shrink its orbit: even at its peak, $a_{\rm final}\simeq0.21$~au, twice the hot Jupiter limit (Section~\ref{sec:tides}). This differs from the eccentric warm Jupiters studied by \citet{Dawson2014}, whose octupole-modulated Kozai cycles occasionally bring them close enough to the star to migrate ``super-slowly.'' Kozai libration is common among small bodies in the Solar System \citep[e.g.,][]{Kozai1962,Williams1971,Nesvorny2003}, and the orbits of the compact stellar triple KIC~8023317 imply libration about $\omega=90^\circ$ \citep{Borkovits2022}. To our knowledge, HD~4113~Ab is the first exoplanet shown to reside in the Kozai resonance.

\subsection{Possible Origins of Kozai Libration}\label{sec:disc_entry}

One interesting feature of HD~4113~Ab is that even its minimum eccentricity over a typical ZLK cycle is $\simeq0.76$. In the TPQ approximation (Section~\ref{sec:kozai}), each orbit follows a single contour in Figure~\ref{fig:libration}, and that of Ab lies well inside the libration island. If Ab formed on a nearly circular orbit, quadrupole-order ZLK cycles driven by C alone would therefore be insufficient to explain its present orbit.
 
One possibility is that planet--planet scattering contributed to the eccentricity excitation of Ab \citep{RasioFord1996,Chatterjee2008}. If HD~4113~A initially hosted two giant planets, their mutual gravitational interactions could have suppressed the ZLK cycles driven by C \citep[e.g.,][]{Takeda2008,PuLai2018}. Interestingly, \citet{Batygin2011} demonstrated that in such a configuration, the ejection of one planet can allow the surviving planet to enter the Kozai resonance (see their Figures~5 and 6). A similar scenario was explored for HR~5183~b by \citet{Mustill2022}, who found that scattering followed by ZLK cycles driven by a stellar companion was particularly effective at reproducing its high eccentricity ($e\simeq0.84$). The nondetection of additional giant planets in the inner HD~4113 system (Section~\ref{sec:additional_planets}) is consistent with such a history.

The dispersal of the protoplanetary disk may also have played a role. As shown by \citet{Batygin2011}, the gravity of a sufficiently massive circumstellar disk can induce rapid apsidal precession and suppress ZLK cycles driven by an inclined outer companion. As the disk dispersed, this precession would have slowed, potentially allowing a planet to enter the Kozai resonance. In simulations of single giant planets in wide binaries, \citet{Roisin2021} found that about one-third of the planets with highly inclined stellar companions ended up librating in the Kozai resonance after disk dispersal.

The libration of HD~4113~Ab may thus be a relic of an earlier phase of dynamical evolution. How long Ab has been in the Kozai resonance remains uncertain, since octupole and higher-order perturbations from C could allow transitions between libration and circulation \citep{LithwickNaoz2011}. Future $N$-body simulations using our measured three-dimensional orbits could test whether such transitions occur in HD~4113 and on what timescales.

\subsection{The Origin of the Retrograde Orbit of HD~4113~Ab}\label{sec:disc_misalignment}

Our joint orbit fit reveals that HD~4113~Ab and C are highly misaligned ($\Delta I=113^{+10}_{-7}{}^\circ$). Although $\Delta I$ varies over a ZLK cycle, HD~4113~Ab remains on a retrograde orbit relative to C in the TPQ approximation, due to conservation of the Kozai constant (Equation~\ref{eq:kozaiK}). Whether Ab was already on a retrograde orbit relative to C when it formed is less clear.

The planet--planet scattering scenario discussed in Section~\ref{sec:disc_entry} could also have excited the orbital inclination of Ab. Recent \textit{Gaia} DR4 studies show that giant planets in the same system tend to be nearly coplanar even when their orbits are eccentric \citep{Handley2026,Lammers2026,KalinowskiAlbrecht2026,Zhang2026}. As discussed by \citet{Choksi2026}, gravitational interactions between planets starting on nearly coplanar orbits predominantly act in the orbital plane, which naturally excites eccentricities more readily than inclinations. In their simulations, equipartition ($i\sim e$) is reached only in sufficiently crowded initial configurations. Observational selection effects may also play a role. \citet{Lu2026} found that the largest mutual inclinations in their planet--planet scattering simulations typically included distant outer planets ($P\gtrsim30$~yr), whose orbits are more difficult to constrain with \textit{Gaia} DR4 astrometry and existing RVs alone.

In the case of HD~4113, the extreme eccentricity and retrograde orbit of Ab could also arise from a different origin. For example, the protoplanetary disk in which Ab formed may have already been highly inclined to the orbit of C. Such a configuration could arise if C formed through turbulent fragmentation of the parent molecular cloud core \citep[e.g.,][]{Bate2018}. In such a scenario, the mutual inclination between Ab and C would be largely primordial. Subsequent planet--planet scattering could then have excited the eccentricity of Ab without substantially changing its orbital plane.

Measuring the stellar inclination of HD~4113~A could help distinguish these possibilities. If the stellar spin axis was initially aligned with the protoplanetary disk and has retained its orientation, it would trace the plane in which Ab formed. The stellar inclination, $i_\star$, can be constrained from the stellar rotation period, radius, and $v\sin i_\star$ \citep[e.g.,][]{MasudaWinn2020,Bowler2023} and compared with $i_{\rm C}\simeq87^\circ$ and $i_{\rm Ab}\simeq37^\circ$. 

A measured $i_\star\simeq90^\circ$ would imply a minimum stellar obliquity of ${\sim}53^\circ$ with respect to Ab, while remaining consistent with alignment with C. Such a configuration would suggest that Ab was tilted away from its natal disk through subsequent dynamical interactions. Conversely, $i_\star\simeq40^\circ$ would imply a minimum stellar obliquity of ${\sim}47^\circ$ with respect to C, while remaining consistent with alignment with Ab. If C's orbital plane has remained largely unchanged since formation, this configuration would favor a primordial misalignment between the protoplanetary disk and the brown dwarf's orbit. For a ${\sim}5$~Gyr old G dwarf, however, obtaining a precise rotation period and $v\sin i_\star$ is challenging.

\subsection{Metal-Rich Hosts, Brown Dwarf Companions, and Dynamically Active Architectures}\label{sec:disc_metallicity}
Giant planets preferentially orbit metal-rich stars \citep{Santos2004,FischerValenti2005,Johnson2010}, as expected if solids in a metal-rich disk can increase the efficiency of core accretion. Metal-rich disks may also favor the formation of multiple giant planets, as stars hosting multiple giant planets are more metal-rich than those hosting a single giant planet \citep{Rosenthal2024}. Giant planets at 0.1--1~au around metal-rich stars span a wider range of eccentricities than those around metal-poor stars, as expected from planet--planet scattering \citep{DawsonMurrayClay2013,Morgan2026a}. HD~4113~A is itself metal-rich ($\rm [Fe/H]=+0.20\pm0.04$; \citealt{Tamuz2008}), consistent with the potential scattering origin for Ab's present orbit proposed in Section~\ref{sec:disc_entry}.

Brown dwarf companions, on the other hand, show little preference for metal-rich hosts \citep{MaGe2014,MaldonadoVillaver2017}, with recent evidence for an anticorrelation between their occurrence and host metallicity \citep{Thompson2026}. Like stellar companions, brown dwarfs at tens of au are thought to form through gravitational fragmentation of a massive circumstellar disk or the parent molecular cloud core \citep[e.g.,][]{Offner2023,XuanBowler2026}. Interestingly, HD~4113~Ab ($q\simeq0.23\%$) and C ($q\simeq5.1\%$) lie on opposite sides of the mass ratio desert (i.e., the brown dwarf desert) at $q\sim2\%$ \citep[e.g.,][]{Thompson2026,GaiaDR4Desert2026}. The two companions may thus represent both formation pathways within the same system, with Ab forming by core accretion and C by fragmentation.

Simulations of disk fragmentation also produce brown dwarf binaries that remain bound to the host star \citep{StamatellosWhitworth2009}. Intriguingly, HD~4113~C may itself be an unresolved brown dwarf binary, which could explain its low luminosity for its dynamical mass \citep{Cheetham2018,Brandt2021}, as was recently shown for Gliese~229~B \citep{Xuan2024}.

If so, HD~4113 would bear a striking resemblance to HIP~79431, in which a metal-rich M dwarf ($[{\rm Fe/H}]=+0.4\pm0.1$) hosts an eccentric warm Jupiter and an outer brown dwarf binary at a projected separation of $\simeq$30~au \citep{Morgan2026d}. In both systems, the inner giant planet plausibly formed by core accretion in a metal-rich disk, while the outer substellar companions more likely formed by fragmentation. The mutual inclination in HIP~79431, however, remains poorly constrained ($\Delta I=34^{+40}_{-26}{}^\circ$). Measurements of mutual inclinations with \textit{Gaia} DR4 for a larger sample could reveal whether large misalignments like that of HD~4113 are common in systems hosting both a giant planet and a brown dwarf.

\subsection{Prospects with \textit{Gaia} DR5}\label{sec:disc_dr5}

An interesting prospect with \textit{Gaia} DR5 is to determine how close HD~4113~Ab lies to the Kozai equilibrium (Section~\ref{sec:kozai}). While the orbital inclination and longitude of the ascending node of C are both constrained to better than $1^\circ$, the uncertainties on $i_{\rm Ab}$ and $\Omega_{\rm Ab}$ remain relatively large. The 77 \textit{Gaia} DR4 transits of HD~4113~A span 5.1~yr, covering $\simeq3.6$ orbits of Ab. With 10.5~yr of observations, DR5 should roughly double the number of transits and cover $\simeq7$ orbits of Ab, improving our constraints on both $\Delta I$ and $\omega_1$. Even at the same per-transit precision, the additional transits should shrink the uncertainties on $i_{\rm Ab}$ and $\Omega_{\rm Ab}$. Since these two angles dominate the uncertainty on $\Delta I$, DR5 will further constrain the three-dimensional architecture of the system. 

In the resonant giant planet system GJ~876, the inferred libration amplitudes of mean-motion resonant angles have decreased as more RV measurements became available \citep{Millholland2018}. If DR5 favors a much smaller libration amplitude for HD~4113~Ab, the planet may maintain a nearly constant eccentricity of $\simeq0.9$. Together with future N-body simulations, a tighter constraint on the libration amplitude may help distinguish between the different resonance capture scenarios discussed in Section~\ref{sec:disc_entry}.

\section{Conclusion}\label{sec:conclusion}
In this paper, we combine \textit{Gaia} DR4 epoch astrometry with \textit{Hipparcos} astrometry, RVs, and relative astrometry to measure the three-dimensional orbits of the highly eccentric giant planet HD~4113~Ab and its outer brown dwarf companion HD~4113~C. We summarize the main results below.

\begin{itemize}
\setlength{\itemsep}{0pt}
\setlength{\parskip}{0pt}

\item We find that HD~4113~Ab orbits retrograde relative to the brown dwarf, with a mutual inclination of $\Delta I=113^{+10}_{-7}{}^\circ$. Only 0.6\% of the posterior draws yield prograde orbits. The measured inclination of Ab ($i_{\rm Ab}=37^{+12}_{-8}{}^\circ$) implies a true mass of $2.5^{+0.5}_{-0.6}\,M_{\rm Jup}$.

\item Our secular analysis suggests that HD~4113~Ab is in the Kozai resonance, with its argument of periastron relative to the invariable plane librating about $90^\circ$. Its eccentricity typically oscillates between $\simeq0.76$ and $\simeq0.92$ and is near its maximum today. To our knowledge, HD~4113~Ab is the first exoplanet shown to exhibit Kozai libration.

\item HD~4113~Ab reaches a minimum periastron distance of $\simeq0.11$~au over a typical ZLK cycle. Even at maximum eccentricity, tidal circularization within the system's age of $\sim5$~Gyr would require an implausibly low modified tidal quality factor ($Q'\lesssim100$). HD~4113~Ab thus illustrates that even sustained ZLK cycles driving a giant planet to $e\simeq0.9$ do not necessarily lead to the formation of a hot Jupiter.

\item Our joint RV and astrometric injection--recovery tests strongly disfavor the presence of additional planets massive enough to suppress the Kozai libration of Ab in either of the two narrow regions of dynamical stability ($a\lesssim0.03$~au and 4.2--5.3~au).

\item The wide stellar companion HD~4113~B has a semimajor axis of $a_{\rm B}=2400^{+900}_{-600}$~au and an orbit nearly perpendicular to that of C ($\Delta I_{\rm BC}=85^{+15}_{-18}{}^\circ$). While B may have tilted the orbit of C over the lifetime of the system, we expect it to have had little effect on the mutual inclination between Ab and C.

\end{itemize}

\textit{Gaia} DR5 astrometry will further constrain the orbital orientation of HD~4113~Ab and hence its mutual inclination with C. Measuring the stellar inclination could help determine whether this misalignment is primordial. Finally, dedicated $N$-body simulations could test whether planet--planet scattering in the presence of a brown dwarf companion can reproduce both the retrograde orbit and Kozai libration of HD~4113~Ab.

\begin{acknowledgments}
We thank Nick Choksi, Brendan Bowler, and Jingwen Zhang for helpful discussions. J.W.X. is grateful for support from the Heising-Simons Foundation 51 Pegasi b Fellowship (grant \#2025-5887). D.Z.S. acknowledges funding support from JWST GO 5959, which was provided by NASA through a grant from the Space Telescope Science Institute.

This research has made use of the VizieR catalog access tool,
CDS, Strasbourg, France (doi:10.26093/cds/vizier). The
original description of the VizieR service was published in
\citet{Ochsenbein2000}. This work has made use of data from the European Space Agency (ESA) mission \textit{Gaia} (\url{https://www.cosmos.esa.int/gaia}), processed by the \textit{Gaia} Data Processing and Analysis Consortium (DPAC,
\url{https://www.cosmos.esa.int/web/gaia/dpac/consortium}). Funding for the DPAC has been provided by national institutions, in particular the institutions participating in the \textit{Gaia} Multilateral Agreement.

\end{acknowledgments}

\facilities{Gaia, HIPPARCOS, Euler1.2m (CORALIE), Keck:I (HIRES), Magellan:Clay (PFS, MIKE), VLT:Melipal (SPHERE), VLTI (GRAVITY)}

\software{
\texttt{numpy} \citep{Harris2020},
\texttt{matplotlib} \citep{Hunter2007},
\texttt{corner} \citep{Foreman-Mackey2016},
\texttt{Octofitter} \citep{Thompson2023}, 
\texttt{lofti\_gaia} \citep{Pearce2020},
\texttt{Julia} \citep{Bezanson2017}, and
\texttt{Pigeons} \citep{Surjanovic2023}
}

\clearpage
\appendix

\section{Orbit-Fit Parameters}\label{sec:Orbit_Fit_PARAMETERS} 
\begin{figure*}[!htb]
\begin{center}
{\includegraphics[width=0.95\linewidth]{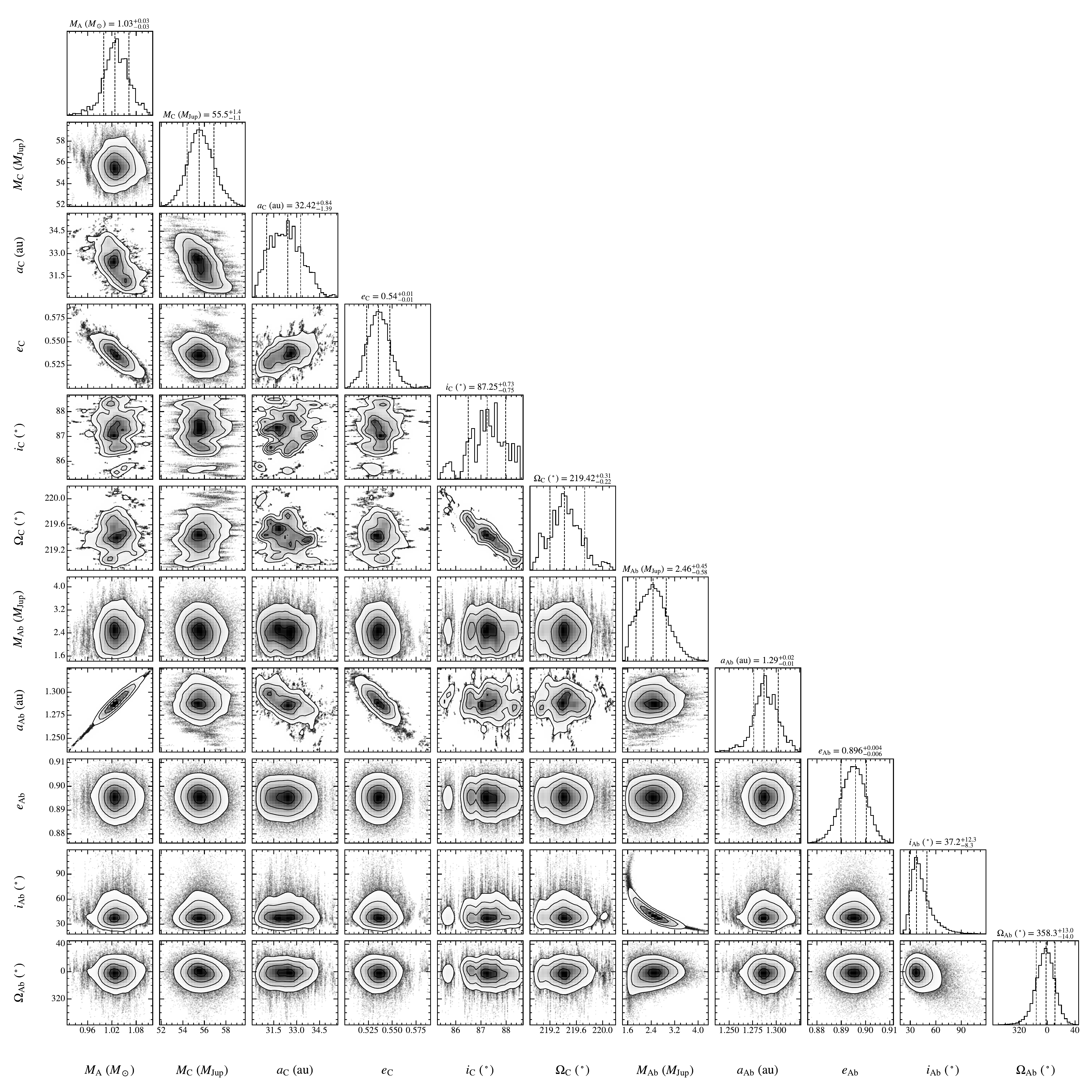}
\caption{Joint posterior distributions and covariances of the orbital parameters of HD~4113~Ab and HD~4113~C. Panels show the mass of the host star ($M_{\rm A}$) and the mass ($M$), semimajor axis ($a$), eccentricity ($e$), inclination ($i$), and ascending node ($\Omega$) of C and Ab; $a$ is derived from the fitted period and masses. Dashed lines and titles give the marginal MAP value and the bounds of the 68.3\% highest-density interval that contains it (Table~\ref{tab:hd4113_system_orbital_params}), computed from all 65,536 posterior draws.}\label{fig:corner_plot}} 
\end{center}
\end{figure*}

Figure~\ref{fig:corner_plot} shows the joint posterior distributions of the masses and orbital parameters of HD~4113~Ab and HD~4113~C, and Table~\ref{tab:hd4113_system_orbital_params} lists the fitted and derived parameters from the joint \texttt{Octofitter} fit.

\onecolumngrid
\clearpage
\section{Astrometric Fits to HD~4113~A\lowercase{b} and C}\label{app:B}
\begin{figure*}[!htb]
\centering
\includegraphics[width=\textwidth]{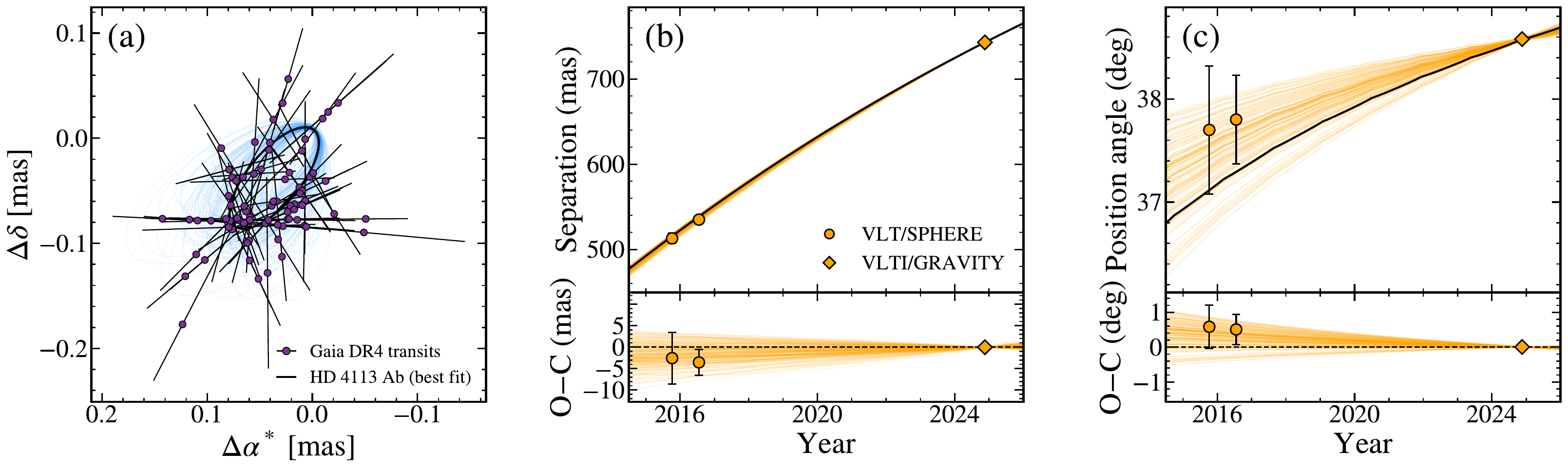}
\caption{Astrometric constraints on the orbits of HD~4113~Ab and C. (a) Gaia DR4 epoch astrometry of HD~4113~A. The black curve displays the orbit of A's photocenter about the A--Ab barycenter due to Ab for the highest-posterior draw and the blue curves represent 200 posterior draws. Purple points represent the 77 DR4 transits, plotted as along-scan residuals relative to the model track, with $\pm1\sigma$ uncertainties along the scan direction. The barycentric motion and the reflex motion due to C are removed. Panels (b) and (c) show the separation and position angle of HD~4113~C relative to A versus time, respectively. The VLT/SPHERE data (circles) and VLTI/GRAVITY (diamond) relative astrometry are plotted with the highest-posterior orbit (black) and 200 posterior draws (orange). The lower panels show the residuals.}\label{fig:hd4113_gaiastar_relative_astrometry}
\end{figure*}

Figure~\ref{fig:hd4113_gaiastar_relative_astrometry} shows the Gaia DR4 epoch astrometry of HD~4113~A and the relative astrometry of HD~4113~C used in our fit. With the barycentric motion and the reflex motion due to C removed, the 77 DR4 transits (median along-scan uncertainty of 49~$\mu$as), spanning 3.6 orbits of Ab, trace the star's $\simeq$67~$\mu$as photocenter orbit at $\simeq$4$\sigma$ significance. Most of the DR4 transits fall near apastron, where the planet spends a disproportionate fraction of its orbital period. The fit reproduces the separation and position angle of C to within $\simeq$1.2$\sigma$ at the two SPHERE epochs and within 1$\sigma$ at the GRAVITY epoch, whose 0.1~mas precision dominates the constraint on the orbit of C.

\onecolumngrid
\clearpage
\section{Orbit of HD~4113~B}\label{app:C}

We use \texttt{lofti\_gaia} \citep{Pearce2020} to constrain the orbit of HD~4113~B from the relative astrometry and RV at a single \textit{Gaia} epoch. For B, we adopt a mass of $0.56\,M_\odot$ \citep{Mugrauer2014} and use its \textit{Gaia} DR4 position, proper motion, and RV. For the inner system (A, Ab, and C), we use the barycentric position and proper motion from our joint orbit fit. This correction is important because the reflex motion of A induced by C contributes $\simeq1.4$~mas\,yr$^{-1}$ to the DR4 proper motion of A, about 40\% of the relative proper motion between B and the inner system. Similarly, we correct the DR4 RV of HD~4113~A for the reflex motion induced by Ab and C.

\begin{figure*}[!htb]
\centering
\includegraphics[width=0.9\textwidth]{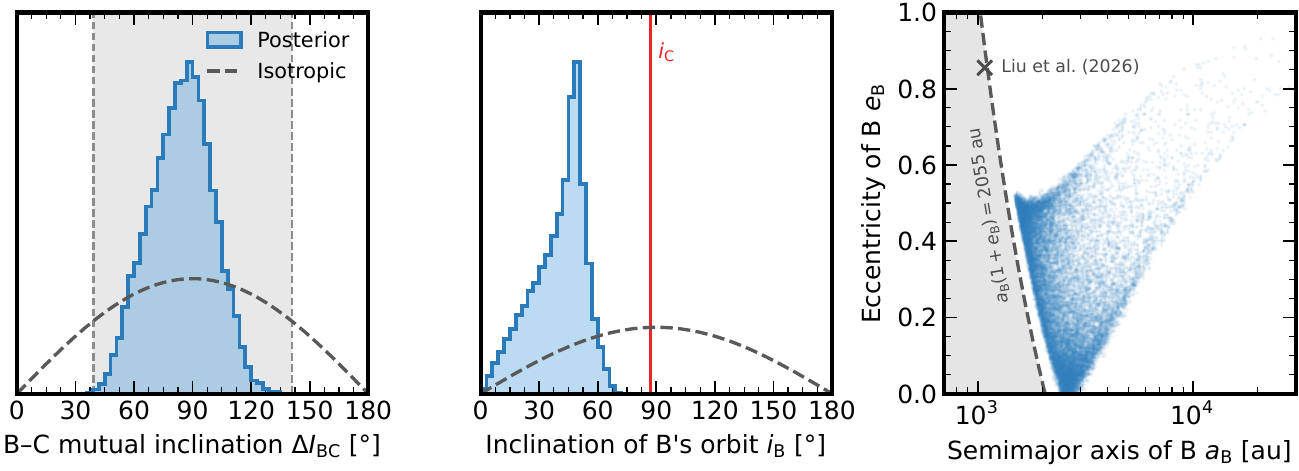}
\caption{Orbit of HD~4113~B inferred with \texttt{lofti\_gaia}. The left and middle panels show the posterior distributions of $\Delta I_{\rm BC}$ and $i_{\rm B}$, respectively, compared with isotropic priors (dashed curves). The red band marks the 68\% credible interval for $i_{\rm C}$. The classical ZLK window (gray band) contains $>99.9\%$ of the posterior draws, compared with 77\% for isotropic orientations. The right panel shows the joint posterior of $a_{\rm B}$ and $e_{\rm B}$. Orbits in the gray region, including that adopted by \citet{Liu2026} (cross), have apastron distances smaller than the projected separation of B (2055~au) and are therefore excluded.}\label{fig:hd4113B}
\end{figure*}

For each accepted orbit of B, we randomly draw an orbit of C from our posterior distribution and calculate their mutual inclination $\Delta I_{\rm BC}$, shown in Figure~\ref{fig:hd4113B}. We note that \citet{Liu2026} adopted $a_{\rm B}=1078$~au and $e_{\rm B}=0.855$ for HD~4113~B for their simulations. The corresponding apastron distance of $\simeq2000$~au is smaller than the observed projected separation of 2055~au and therefore ruled out.

\clearpage
\newpage

\bibliography{sample701}{}
\bibliographystyle{aasjournalv7}



\end{document}